\documentclass[11pt]{article}
\usepackage[T1]{fontenc}
\usepackage{lmodern}
\usepackage[margin=1in]{geometry}
\usepackage{amsmath,amssymb,amsthm,mathtools}
\usepackage{microtype}
\usepackage[hidelinks]{hyperref}
\newtheorem{theorem}{Theorem}[section]
\newtheorem{lemma}[theorem]{Lemma}
\newtheorem{proposition}[theorem]{Proposition}
\newtheorem{corollary}[theorem]{Corollary}
\theoremstyle{definition}

\theoremstyle{remark}

\newcommand{\E}{\mathbb E}
\newcommand{\Qsq}{\mathcal Q}

\DeclareMathOperator{\Var}{Var}
\DeclareMathOperator{\Cov}{Cov}
\allowdisplaybreaks
\title{Average-Case Shellsort:\\Pass--Comparison Tradeoffs and Deterministic Construction}
\author{Wei Pang\\\texttt{pangweitf@bupt.cn}}
\date{}
\hypersetup{
  pdftitle={Average-Case Shellsort: Pass-Comparison Tradeoffs and Deterministic Construction},
  pdfauthor={Wei Pang}
}
\begin{document}
\maketitle
\begin{abstract}
We study ordinary Shellsort with an input-independent decreasing gap
table, charging all key comparisons. Let $A_p(n)$ be its minimum
uniform-permutation mean among tables of at most $p$ passes.
We construct an explicitly sampleable distribution showing, for an
absolute constant $C$ and all $n\ge2$, $p\ge1$,
\[
 A_p(n)\le Cnp
       \bigl(n^3\lceil\log_2(2n)\rceil\bigr)^{1/(p+3/2)}.
\]
The construction combines prime gaps that reduce uncertainty on the
original random input with a coprime suffix valid for each entrance state.
A second-moment interface joins the phases without resampling their
intermediate chains. A Frobenius bound pays the final insertion pass.
In particular, at $p=\lfloor c\log n\rfloor$ the limiting mean coefficient
is $O(ce^{3/c})$ for $0<c\le1$, compared with the classical
$\Omega(ce^{1/c})$ lower bound. We also give a pointwise randomized-table
bound $2^{58}np\,n^{4/(p+1/2)}$ for every fixed input.
Separately, we approximate the complete mean of any legal table to
additive error one deterministically in $\exp(n^{2/3+o(1)})$ time and
polynomial space. The reduction uses coupled Boolean evaluations and
the comparator-circuit pseudorandom generator of Cavalar and Lu.
Enumerating our support then deterministically selects a table meeting
the mean upper bound, up to additive two, when $p=O(\log n)$.
Our companion manuscript independently establishes unrestricted average
order $\Theta(n\log n)$ and a subexponential deterministic construction;
Du and Wan independently obtain the same optimal average order.
The results here refine the pass-dependent bounds and improve the
deterministic preprocessing guarantee. They do not determine the optimal
general exponent or give a polynomial-time deterministic construction.
\end{abstract}

\section{Introduction}
An ordinary Shellsort table is a sequence
$H=(h_1,\ldots,h_s)$ with $n>h_1>\cdots>h_s=1$.
At gap $h$, ordinary insertion sort acts on each residue class modulo $h$.
The table is chosen before observing the input. We count every key
comparison, including the unsuccessful comparisons stopping insertions,
and write
\[
 \overline C(H)=\E_{\Pi\sim\operatorname{Unif}(\mathfrak S_n)}C(H,\Pi),
 \qquad A_p(n)=\min_{|H|\le p}\overline C(H).
\]
Positions and ranks start at zero; logarithms are natural unless a base
is given. Construction time is charged separately from sorting with the
resulting table. Time bounds are bit complexities in numerical $n$.
For a rank array $A$, let
$F(A)=\sum_i|A_i-i|$ and $\Qsq(A)=\sum_i(A_i-i)^2$.

Our companion manuscript, \emph{Optimal Expected Comparisons in Classical
Shellsort with Random Gaps}~\cite{companion2026}, independently establishes
an input-independent distribution on strictly decreasing tables with
$\Theta(n\log n)$ expected complete comparisons for every fixed input.
It also obtains, by averaging, a deterministic table with optimal
uniform-input mean. Its proof uses batches of at most four ordinary
passes, a threshold Fourier estimate and complete-cost amortization.
Du and Wan~\cite{duwan2026} independently establish the same optimal
average order by a different construction and also give a randomized
polynomial-time algorithm for finding a good table.

The present paper continues our companion manuscript. It asks how the
comparison guarantee depends on a prescribed pass allowance and improves
the deterministic preprocessing bound. The companion manuscript already
constructs an average-optimal table deterministically in
$\exp(O(n\log\log n/(\log n)^2))$ time and polynomial space.
We obtain $\exp(n^{2/3+o(1)})$ time through an additive-one mean oracle
for every legal table and extraction from structured supports.
Thus the new contribution is not the first deterministic construction,
nor a repetition of our independently obtained optimal-average-order
result. These earlier results remain contributions of the companion
manuscript.

\begin{theorem}[Uniform pass--comparison tradeoff]\label{main:hybrid}
There is an absolute $C$ such that, for all $n\ge2$ and integers $p\ge1$,
an input-independent finite distribution on legal tables with at most
$p$ passes obeys
\begin{equation}
 \E_{H,\Pi}C(H,\Pi)\le
 Cnp\bigl(n^3\lceil\log_2(2n)\rceil\bigr)^{1/(p+3/2)}.
 \label{main:hybrid-bound}
\end{equation}
Its generator has expected polynomial running time. Consequently
$A_p(n)$ satisfies the same upper bound.
\end{theorem}
The expectation here includes the original uniform permutation.
The preparation argument does not give this stronger exponent for every
fixed input. Theorem~\ref{cop:uniform} gives a separate, weaker
pointwise randomized bound with exponent $4/(p+1/2)$.

For logarithmic budgets put
\[
 K_*(c)=\limsup_{n\to\infty}
          \frac{A_{\lfloor c\log n\rfloor}(n)}{n\log n}.
\]
Proposition~\ref{cop:K} and Theorem~\ref{hyb:coefficient} imply, with
absolute positive constants $a,C$, that
\begin{equation}
 a ce^{1/c}\le K_*(c)\le Cce^{3/c},\qquad 0<c\le1.
 \label{main:coefficient}
\end{equation}
This makes the dependence on a small pass coefficient quantitative.
It leaves an exponent gap, and is not a tight general average-case bound.
The all-$p$ theorem is also not claimed to dominate specialized
constructions for every fixed small number of passes.

\begin{theorem}[Deterministic mean computation]\label{main:oracle}
For every legal table on $n\ge2$ keys, a uniform deterministic algorithm
returns a rational $\widehat C(H)$ with
$|\widehat C(H)-\overline C(H)|\le1$ in
$\exp(n^{2/3+o(1)})$ time and polynomial working space.
The number of passes is constrained only by legality.
\end{theorem}
The sorting network used in this reduction represents output functions.
Its gate count is not substituted for the actual insertion comparison count.

\begin{theorem}[Deterministic construction]\label{main:construction}
For $p=O(\log n)$, a deterministic algorithm constructs a legal table
of at most $p$ passes whose uniform mean is at most the right side of
\eqref{main:hybrid-bound} plus two. It runs in
$\exp(n^{2/3+o(1)})$ time and polynomial space.
In particular, for each fixed $c>0$ and all sufficiently large $n$,
it constructs a table of at most $\lfloor c\log n\rfloor$ passes and
mean $\Theta_c(n\log n)$.
\end{theorem}
This selects one table for all inputs of each length. Its performance
guarantee concerns uniform inputs, not the worst input of that fixed table.
The preprocessing bound improves the earlier deterministic selection
bound in our companion manuscript. It remains slower than the randomized
polynomial-time construction; these are different algorithmic guarantees.

\paragraph{Methods.}
For prime preparation, threshold the original independent keys.
The output after a true prefix has monotone, count-conserving Boolean
coordinates. Its total positive covariance is controlled by the
original count variance. Averaging over prime gaps makes each off-diagonal
distance collide rarely, giving a recurrence for the sum of marginal
variances. This reduction is charged to the actual complete passes.
An exact centered area identity converts the preparation into a bound
on squared rank displacement, and hence on the mean square of the
suffix's normalized rank-cut discrepancy.

The suffix samples gaps coprime to the preceding gap while preserving
a positive totient ratio. This removes resonant frequencies with one
pass per scale. A Fourier layer bound and a density estimate control
the remaining discrepancy. A coprime-pair conductor bound controls the
terminal cost for each realized input and gap history. Balancing the
preparation's product constraint against the suffix's pass count yields
the exponent three in \eqref{main:hybrid-bound}. All cut thresholds
share the same table; no independence of new residue chains is assumed.

For the deterministic oracle, two coupled Boolean evaluations identify
the position of a marked original key. They express both successful and
stopping comparisons after every true prefix. At dyadic thresholds the
events have comparator circuits with $O(n\log n)$ wires. The wire-based
generator of Cavalar and Lu~\cite{cavalar2022} then gives additive-one
mean estimation. A support of $n^{O(\log n)}$ tables is small enough
to enumerate within that oracle's time bound.

\paragraph{Relation to previous work and scope.}
The optimal-average-order theorem was obtained independently in our
companion manuscript~\cite{companion2026} and by Du and Wan~\cite{duwan2026}.
We cite both developments; the existence of an independently published
result does not negate an independent discovery. No ordering of public
priority is claimed here. Our extensions beyond the companion manuscript
are the explicit pass--comparison tradeoff, the complete-mean oracle,
and the improved deterministic preprocessing bound. The companion's
selection method enumerates threshold-count vectors after a scaled Pratt
prefix; it already provides a subexponential deterministic guarantee.
The external PRG used here is an existing theorem; our contribution using
it is the complete-cost reduction and its algorithmic consequence.
Jiang, Li, and Vit\'anyi~\cite{jlv1999} supply the classical pass-dependent
lower-bound principle, recalled under our exact comparison convention.
Vit\'anyi~\cite{vitanyi2018} further bounds the mean in terms of prescribed
increments. Wei~\cite{wei2026} studies uniform interleavings of a fixed
number of already sorted chains, with the preparation cost excluded.
Its restart model and constrained increment families differ from our
unrestricted original permutation and complete charged process.

General pass-dependent upper bounds also precede this work. Poonen's
product-grid construction~\cite[Theorem 1]{poonen1993} gives at most $p$
passes with worst-case cost $O(pn^{1+O(1/\sqrt p)})$, hence also that
uniform-mean upper bound. Our mean theorem has a different dependence
on $p$; it does not improve that construction's worst-case guarantee.
For three passes, Janson and Knuth~\cite{janson1997} prove
$O(n^{23/15})$ mean cost, stronger than direct substitution of $p=3$
in our uniform theorem. Specialized small-pass bounds and the present
growing-pass tradeoff should therefore be compared separately.

The paper first proves the mean oracle and its extraction principle.
It supplies an adjacent-gap Fourier construction used to develop the
discrepancy estimates, then the one-pass coprime suffix and the prime
preparation. The hybrid and its parameter optimization prove the main
tradeoff. All required analytic and arithmetic interfaces are included.

\section{Deterministic evaluation and extraction of complete tables}
\label{prg:section}

We give a deterministic approximation algorithm for the mean of a
\emph{specified} table, and then use it to select a table from an
explicitly enumerable support.  The algorithm evaluates complete key
comparisons, including the final unsuccessful comparison of an insertion
when one occurs.  Its running time is subexponential in the numerical
array length; it is not a polynomial-time construction.

\begin{theorem}[Deterministic mean oracle]
\label{prg:meanoracle}
Given $n\ge2$ and a strictly decreasing Shellsort table
$H=(h_1,\ldots,h_s)$ with $n>h_1>\cdots>h_s=1$, a deterministic algorithm
computes a rational number $\widehat C(H)$ satisfying
\[
 \bigl|\widehat C(H)-\E_\Pi C_H(\Pi)\bigr|\le1,
\]
where $\Pi$ is a uniform random permutation and $C_H$ counts all key
comparisons in ordinary chain insertion.  The algorithm uses
$\exp(n^{2/3+o(1)})$ bit operations and polynomial working space.
The bounds are uniform over all such tables.
\end{theorem}

The proof uses a pseudorandom generator for comparator circuits, rather
than a generator for computations with a read-once random tape.  The
original input assignment is shared by all passes throughout the argument.
Positions and ranks are indexed from zero through $n-1$.

\subsection{Comparator circuits and biased threshold bits}

A Boolean comparator maps two wire values to their conjunction and
disjunction, in either specified wire order.  We use the following
published result in its wire-count form.

\begin{lemma}[{Cavalar--Lu~\cite[Theorem 16]{cavalar2022}}]
\label{prg:external}
For $N$ input variables, $\ell=N^{\Omega(1)}$ wires, and
$\varepsilon\ge1/\operatorname{poly}(N)$, there is an efficiently
computable pseudorandom generator
$G:\{0,1\}^r\longrightarrow\{0,1\}^N$, where
$r=\ell^{2/3+o(1)}$, such that every Boolean comparator circuit $D$ with
at most $\ell$ wires satisfies
\[
 \left|2^{-r}\sum_{z\in\{0,1\}^r}D(G(z))
       -\Pr_{X\sim\{0,1\}^N}[D(X)=1]\right|\le\varepsilon.
\]
Inputs to these circuits may be positive or negative literals, and the
same input literal may occur on several wires.
\end{lemma}

The allowance for repeated literals is part of the comparator-circuit
model in~\cite{cavalar2022}.  Efficient computability of $G$ is part of
the PRG theorem; we do not infer it from the additional local-circuit
property proved there.  In our application $N=\Theta(n\log n)$,
$\ell=O(N)$, and $\varepsilon$ is an inverse polynomial in $n$.
We enumerate \emph{every} seed, so the estimate is deterministic.

Represent a key below a threshold by bit one.  A gap pass sorts the bits
of each chain with ones first.  Its output can be computed by a fixed
insertion network on the same $n$ wires: execute all adjacent comparisons
of each insertion, including those that ordinary insertion would skip.
This network has the same output as the actual pass and at most
$n(n-1)/2$ gates.  Every decreasing prefix has fewer than $n$ passes,
and hence has a comparator-circuit representation with $n$ wires and
$O(n^3)$ gates.  Gate count here is only an evaluation cost; it is not
the comparison count being approximated.

Write $F_P:\{0,1\}^n\longrightarrow\{0,1\}^n$ for the output map of
a fixed true prefix $P$.  Sorting commutes with thresholding, so this
is the threshold map of that same prefix on ranked inputs.  It is
coordinatewise monotone and preserves the number of ones.

\begin{lemma}[Exact dyadic coins]
\label{prg:coins}
If $0<k<2^b$, a read-once formula using only conjunction and disjunction
on at most $b$ independent fair bits has probability $k/2^b$ of being
one.  It and its complement have comparator-circuit representations
on at most $b$ wires each.  The complementary representation uses
negated input literals and reversed comparator directions.
\end{lemma}

\begin{proof}
Reduce $k/2^b$ to a binary expansion whose last digit is one.  Start
with a fair bit for this last digit and process the preceding digits
from right to left.  If the current probability is $u$, conjoining
with a fresh fair bit changes it to $u/2$, while disjoining changes it
to $(1+u)/2$.  Choose the former for digit zero and the latter for digit
one.  These operations reconstruct the binary expansion exactly.
Each operation is a comparator whose unused output can be left idle.
De Morgan duality proves the assertion about the complement, without
an internal negation gate.
\end{proof}

Use disjoint blocks of $b$ fair variables to produce the original
threshold bits.  A circuit subsequently processing these bits is thus
a circuit on $O(nb)$ wires over independent fair variables.  The value
$p=0$ can be evaluated directly.  Constants, when needed, are also
permitted without extending the circuit model: a comparator on literals
$z$ and $\neg z$ produces both constants.

\subsection{Recovering marked keys and actual insertion costs}

We derive a Boolean expression for an event involving an actual key
after a prefix.  Let $U_0,\ldots,U_{n-1}$ be independent continuous
uniform keys; their relative ranks form a uniform permutation.
For a source index $a$, fix all other threshold bits and put
\[
 Y^e=F_P(X_0,\ldots,X_{a-1},e,X_{a+1},\ldots,X_{n-1}),
 \qquad e\in\{0,1\}.
\]
Monotonicity and count conservation imply that exactly one coordinate
changes from zero to one between $Y^0$ and $Y^1$.  Consequently
\begin{equation}
 \pi_{j,a}=Y_j^1(1-Y_j^0),\qquad
 \sum_{j=0}^{n-1}\pi_{j,a}=1.
 \label{prg:tag-indicator}
\end{equation}

\begin{lemma}[Marked-key events]
\label{prg:marked}
Let $A=P\Pi$.  For $j\notin L\subseteq\{0,\ldots,n-1\}$, define
\[
 R_P(j,L)=\Pr\{A_j<\min_{i\in L}A_i\},
 \qquad R_P(j,\varnothing)=1.
\]
Then
\begin{equation}
 R_P(j,L)=\sum_{a=0}^{n-1}\int_0^1
  \E_p\!\left[Y_j^1(1-Y_j^0)
                   \prod_{i\in L}(1-Y_i^0)\right]\,dp,
 \label{prg:marked-integral}
\end{equation}
where $\E_p$ concerns the $n-1$ original unmarked bits, independently
distributed as $\operatorname{Bernoulli}(p)$.  Both prefix copies use
the same values of those bits.
\end{lemma}

\begin{proof}
Condition on the original key $U_a=p$.  Thresholding all other keys
at $p$ gives the stated product distribution.  As the threshold crosses
$U_a$, the only changed output coordinate is the position of that key.
Thus~\eqref{prg:tag-indicator} detects whether it occupies $j$.
On this event, the keys at positions in $L$ all exceed $U_a$ precisely
when $Y_i^0=0$ for every $i\in L$.  Integrate over $p$ and sum over
the mutually exclusive possible original keys at $j$.
\end{proof}

For an entering array, let
\[
 L_{h,j}=\{j-h,j-2h,\ldots\}\cap\{0,\ldots,n-1\}.
\]
These are the positions preceding $j$ in its $h$-chain.

\begin{lemma}[Complete comparison identity]
\label{prg:comparison}
The mean number of key comparisons in the next gap-$h$ pass is
\begin{equation}
 \E C_h(P\Pi)=n-h
  +\sum_{j=h}^{n-1}\sum_{i\in L_{h,j}}R_P(j,\{i\})
  -\sum_{j=h}^{n-1}R_P(j,L_{h,j}).
 \label{prg:comparison-formula}
\end{equation}
\end{lemma}

\begin{proof}
Successful insertion comparisons count the inversions of the entering
chain.  Their expectation is the double sum in the formula.  There are
$n-h$ nonfirst chain positions.  Inserting the key from such a position
makes one final unsuccessful comparison unless that key is smaller than
every preceding key in its chain.  Subtracting those record-minimum
events gives the remaining two terms.  The order among the preceding
keys may have changed during insertion, but their set is unchanged,
which is all these events require.
\end{proof}

\begin{lemma}[Small circuits for marked events]
\label{prg:event-circuit}
At a dyadic threshold $p=k/2^b$, every integrand event in
\eqref{prg:marked-integral} is computed by a comparator circuit with
at most $2(n-1)b+4$ wires over $(n-1)b+1$ independent fair variables.
It has polynomially many gates.
\end{lemma}

\begin{proof}
The first copy uses the dyadic coins for unmarked inputs and constant
one at source $a$, and outputs $Y^1$.  For the second copy, complement
each unmarked coin, put constant one at source $a$, and reverse every
comparator direction of the prefix.  This is the dual computation for
the input whose marked source is zero; it outputs $1-Y^0$.
The two copies share all their original fair variables.  Repeated input
literals, with their appropriate signs, implement this sharing without
a fan-out gate.  Two copies of the literal pair $z,\neg z$ supply the
two constant-one wires, accounting for the four extra wires and one
extra input variable.

Select wire $j$ from the first copy and the distinct wires indexed by
$\{j\}\cup L$ from the second.  Conjoin their values by successive
comparators.  The result is exactly
$Y_j^1(1-Y_j^0)\prod_{i\in L}(1-Y_i^0)$, and each selected wire is
used only once.  No arbitrary internal NOT operation or copying of
an intermediate value has been introduced.  Lemma~\ref{prg:coins}
and the prefix-network representation prove the size bounds.
\end{proof}

\subsection{Certified integration and the oracle}

We use a uniform, explicitly bounded grid rather than numerical
integration with an unproved error estimate.  For every Boolean function
$f$ of $d$ original bits, the function
$v(p)=\E_{\operatorname{Bernoulli}(p)^d}f$ satisfies
\begin{equation}
 |v(p)-v(q)|\le d|p-q|.
 \label{prg:probability-lipschitz}
\end{equation}
Indeed, couple the two bit vectors using the same $d$ independent
uniform numbers.  The probability that any coordinate differs is at
most $d|p-q|$.  This argument does not require $f$ to be monotone.
It follows that a left-endpoint grid of $M$ equal intervals approximates
$\int_0^1v(p)\,dp$ within $d/(2M)$.

\begin{proof}[Proof of Theorem~\ref{prg:meanoracle}]
Choose
\begin{equation}
 M=2^{\lceil\log_2(64n^6)\rceil},\qquad
 b=\log_2M,\qquad \varepsilon=\frac1{64n^5}.
 \label{prg:parameters}
\end{equation}
At each nonzero grid point $p=k/M$, use Lemma~\ref{prg:external} with
$N=(n-1)b+1$ and $\ell=2(n-1)b+4$.  Average the relevant Boolean event
over all generator seeds.  Lemma~\ref{prg:event-circuit} makes the error
at most $\varepsilon$.  At $p=0$ evaluate the event directly.
The estimate of every integral in~\eqref{prg:marked-integral} consequently
has error at most
\begin{equation}
 \varepsilon+\frac{n}{2M}.
 \label{prg:one-integral-error}
\end{equation}
The generator is universal for its circuit class, so this guarantee
does not require a union bound over prefixes, events, or later choices.

Expand~\eqref{prg:comparison-formula} using
\eqref{prg:marked-integral}, and sum over the table.  For a single pass,
there are at most $n(n+1)/2$ occurrences of $R_P$, and each contributes
$n$ integrals.  There are at most $n-1$ passes.  Thus fewer than $n^4$
signed integral terms suffice.  The integer terms $n-h$ are exact.
Using the absolute errors of all terms gives
\begin{equation}
 \left|\widehat C(H)-\E_\Pi C_H(\Pi)\right|
 \le n^4\left(\varepsilon+\frac{n}{2M}\right)<1.
 \label{prg:total-error}
\end{equation}
This accounts for the signs in the comparison formula and does not
assume cancellation of numerical errors.

There are polynomially many terms and grid points.  Every circuit has
polynomial size and can be simulated in polynomial time and space.
Since $N=\Theta(n\log n)$ and $\ell=O(N)$, the seed length in
Lemma~\ref{prg:external} is $r=n^{2/3+o(1)}$.  Enumerating all $2^r$
seeds therefore dominates the running time and gives the asserted
$\exp(n^{2/3+o(1)})$ bound.  The generator itself is efficiently
computable, so a seed can be processed in polynomial space.

All averages are rational: their denominators divide $M2^r$.
The seed counter, the event counters, and the final signed accumulator
have polynomially many bits.  Process one term, grid point, and seed
at a time, retaining the given table and the necessary counters.
This proves the polynomial working-space bound.  The finitely many
small lengths can equivalently be handled by direct enumeration.
\end{proof}

The same method also evaluates the mean squared rank displacement,
using only one-point output probabilities.

\begin{corollary}[Quadratic-potential oracle]
\label{prg:quadratic}
For any specified decreasing prefix $P$, its mean
$\E_\Pi\Qsq(P\Pi)$ has a deterministic additive-one approximation in
$\exp(n^{2/3+o(1)})$ time and polynomial working space.
\end{corollary}

\begin{proof}
For a binary low-key word $x$ with $K$ ones, put
\[
 A(x)=\sum_{i=0}^{n-1}ix_i-\frac{K(K-1)}2.
\]
For a rank permutation $a$, summing its low-key threshold words
$x^{(K)}$ gives the exact identity
$\Qsq(a)=2\sum_{K=0}^nA(x^{(K)})$.  Define
$a_P(p)=\E_{\operatorname{Bernoulli}(p)^n}A(F_PX)$.
Since
\[
 \int_0^1p^K(1-p)^{n-K}\,dp
   =\frac1{(n+1)\binom nK},
\]
uniformity of the original rank-$K$ subset gives
\begin{equation}
 \E_\Pi\Qsq(P\Pi)=2(n+1)\int_0^1a_P(p)\,dp.
 \label{prg:quadratic-integral}
\end{equation}
Flipping one original bit changes the output at one position $J$ and
raises the count from $K$ to $K+1$, so its area change is $J-K$,
of absolute value at most $n$.  Coupling the original inputs gives
$|a_P(p)-a_P(q)|\le n^2|p-q|$.

At every dyadic grid point, approximate each output marginal to
$\varepsilon$ by the PRG, and subtract the exact count term
$\binom n2p^2$.  The area error is at most
$n(n-1)\varepsilon/2$.  With the parameters
\eqref{prg:parameters}, the combined integration and PRG error in
\eqref{prg:quadratic-integral} is at most
\[
 (n+1)n^2\left(M^{-1}+\varepsilon\right)<1.
\]
The dyadic-coin-plus-prefix circuits have $O(n\log n)$ wires.
The time and space analysis is the same as for the mean oracle.
\end{proof}

\subsection{Selecting one complete table}

The extraction step needs only the size and effective enumerability
of a support.  It does not need the probabilities assigned to its
individual tables.

\begin{theorem}[Deterministic support extraction]
\label{prg:extract}
Suppose that $\mathcal S_n$ is a nonempty, explicitly enumerable set
of legal complete tables, with
$|\mathcal S_n|\le\exp(O(\log^2n))$.  Assume its tables can be
enumerated with this total time bound times a polynomial factor and
polynomial working space.  If a distribution supported on
$\mathcal S_n$ has complete uniform-input mean at most $B_n$, then
a deterministic algorithm selects $H_n\in\mathcal S_n$ satisfying
\[
 \E_\Pi C_{H_n}(\Pi)\le B_n+2.
\]
The selection uses $\exp(n^{2/3+o(1)})$ bit operations and polynomial
working space.  Every property satisfied by each table of
$\mathcal S_n$ is retained.
\end{theorem}

\begin{proof}
Apply Theorem~\ref{prg:meanoracle} to each enumerated table and retain
one minimizing $\widehat C$, using a fixed lexicographic rule for ties.
Finite averaging supplies some $H^*\in\mathcal S_n$ with mean at most
$B_n$.  Therefore
\[
 \E C_{H_n}\le\widehat C(H_n)+1
       \le\widehat C(H^*)+1\le B_n+2.
\]
The support-size factor $\exp(O(\log^2n))$ is absorbed in
$\exp(n^{2/3+o(1)})$.  Enumerating the support sequentially and retaining
only the current best table preserves polynomial space.
\end{proof}

For a family with at most $A\log(2n)$ passes, where $A$ is fixed,
there are at most $n^{A\log(2n)+1}=\exp(O_A(\log^2n))$ possible
tables.  In particular, an explicit construction whose choices are
integer gaps in prescribed intervals has a support of the required
size, provided its legality tests and interval enumeration take
polynomial time.  Thus Theorem~\ref{prg:extract} preserves the support's
pass budget exactly.  The preprocessing improvement comes from the
deterministic mean oracle; the resulting sorting procedure remains
ordinary Shellsort on one fixed table.

\section{An explicit distribution with an adjustable pass budget}
\label{pair:section}

We give a self-contained adjacent-gap construction.  Its constants depend
on a fixed sampling window; the window is independent of the input length
and of the input permutation.  Allowing this dependence permits a small
coefficient in the logarithmic pass count, without asserting a sharp
comparison constant.

\begin{theorem}[Adjacent-pair distribution]\label{pair:distribution}
Fix rational numbers $0<u<v<1$.  There are explicitly determined constants
$K_{u,v},D_{u,v}<\infty$ and an explicit input-independent finite-support
distribution on legal Shellsort tables $H$ on $n\ge2$ keys such that
\begin{equation}
 \max_{A\in\mathfrak S_n}\E_H C(H,A)
       \le K_{u,v}n\log(2n),
 \qquad
 |H|\le \frac{2\log n}{\log(1/v)}+D_{u,v}.
 \label{pair:distribution-bounds}
\end{equation}
Every support table is strictly decreasing and ends in one.  Its support
and its rational probabilities can be enumerated by a finite recursion.
The distribution has an expected polynomial-time generator.
\end{theorem}

The proof uses a deterministic inequality for binary states sorted at two
adjacent gaps.  Consequently all later conditioning retains the true
intermediate array.  In particular, no independence assumption is made
about newly formed chains.

\subsection{Sortedness, displacement, and exact binary states}

Positions and ranks are $0,\ldots,n-1$.  For a rank permutation $A$, put
\[
 F(A)=\sum_{i=0}^{n-1}|A_i-i|,
 \qquad \Qsq(A)=\sum_{i=0}^{n-1}(A_i-i)^2.
\]
An array is $b$-sorted if each of its residue classes modulo $b$ is sorted.
For a rank threshold $1\le k<n$, mark the small keys by
$x_i=\mathbf1_{\{A_i<k\}}$, with ones before zeros in each sorted chain.
Extend a binary array by ones to the left and zeros to the right of its
finite domain.  This convention makes every established sortedness relation
$x_i\ge x_{i+b}$ valid on the whole integer line.

\begin{lemma}[Elementary pass properties]\label{pair:pass-properties}
A complete gap-$h$ pass preserves sortedness at every previously established
gap.  It does not increase $F$, $\Qsq$, or the inversion count of any binary
threshold array.  Its complete comparison count satisfies
\begin{equation}
 C_h(A)\le n+\frac{2F(A)}h
            \le n+\frac{2\sqrt{n\Qsq(A)}}h.
 \label{pair:comparison-bound}
\end{equation}
\end{lemma}

\begin{proof}
Suppose first that a binary array is $b$-sorted.  Write $r+b=r'+qh$, with
$0\le r,r'<h$ and $q\ge0$.  Translation by $b$ sends position $r+th$ to
$r'+(t+q)h$.  The inequalities before the pass say that every one on the
second chain has a one at its predecessor $b$ positions earlier.  Counting
with the padded endpoints gives the corresponding inequality between the
two chain boundary indices.  After sorting each chain, this inequality
still says that a one at $i+b$ forces a one at $i$.  Equivalently, in a
finite array at most $q$ initial positions of the second chain lack a
predecessor, so its one-count is at most the first chain's one-count plus
$q$.  This argument also covers chains of unequal lengths.  Apply it at
every rank threshold to obtain preservation for rank permutations.

View insertion sort within a chain as adjacent exchanges in that chain.
For positions $i<j$ and inverted ranks $a>b$, uncrossing the two assignments
cannot increase their sum of absolute displacements: the function
$z\mapsto |i-z|-|j-z|$ is nondecreasing.  For squared displacement the
decrease is exactly $2(j-i)(a-b)\ge0$.  A binary inverted exchange moves
a one left across one or more zeros and cannot increase binary inversions.
These observations prove the three monotonicity statements.

Within one chain, its inversion count is at most its permutation footrule
in chain coordinates.  To verify this, for an inversion $i<j$ of a chain
permutation $\pi$, charge it to $i$ if $j\le\pi_i$, and otherwise to $j$.
The first type charges $i$ at most $(\pi_i-i)_+$ times.  For the second,
the distinct values $\pi_i$ lie strictly between $\pi_j$ and $j$, so it
charges $j$ at most $(j-\pi_j)_+$ times.  Sum over the chains.  Multiplying
their total footrule by $h$ gives the total physical motion between the
entrance and exit, at most $F(A)+F(S_hA)\le2F(A)$.  There is one successful
comparison per chain inversion and at most one extra stopping comparison
per insertion.  This proves the first inequality in
\eqref{pair:comparison-bound}; Cauchy--Schwarz proves the second.
\end{proof}

Fix a $b$-sorted binary array with $k$ ones.  Translate its ideal boundary
from $k$ to zero and relabel its $b$ residue classes.  On the padded integer
line it then has the exact form
\begin{equation}
 x_{r+bj}=\mathbf1_{\{j<\delta_r\}},\qquad
 0\le r<b,\qquad \sum_r\delta_r=0.
 \label{pair:height-state}
\end{equation}
The discrepancy $\delta_r$ is the actual count in a residue class minus
the count in the ideal sorted mask of the \emph{same} total $k$.
Define
\begin{equation}
 \mathcal V_b(x)=\frac1b\sum_r\delta_r^2,
 \qquad Z_b(x)=\sqrt{\mathcal V_b(x)}.
 \label{pair:binary-potential}
\end{equation}
These are deterministic state quantities.  In particular,
$\mathcal V_b$ is not a covariance trace of a hypothetical resampled input.

Let $e_i=x_i-\mathbf1_{\{i<0\}}$.  This error has finite support and total
zero.  After a gap-$h$ pass its new residue discrepancies are exactly the
residue sums of $e$, since that pass preserves those counts.  With
$E(\theta)=\sum_i e_i e^{2\pi\mathrm i i\theta}$, discrete orthogonality
therefore gives
\begin{equation}
 \mathcal V_h(S_hx)=\frac1{h^2}
       \sum_{a=1}^{h-1}|E(a/h)|^2.
 \label{pair:exact-fourier}
\end{equation}
The random threshold total, when thresholds arise from random inputs,
has not been replaced by its mean.

\subsection{A deterministic frequency bound}

\begin{lemma}[Adjacent sortedness and a random window]
\label{pair:frequency-drift}
Suppose that a fixed binary state $x$ is both $b$-sorted and $(b+1)$-sorted.
Let $b\ge2/(v-u)$ and choose $h$ uniformly from
\[
 \mathcal I_b=\{\lceil ub\rceil,\ldots,\lfloor vb\rfloor\}.
\]
Then
\begin{equation}
 \E_h\mathcal V_h(S_hx)
   \le C_0\bigl(1+\mathcal V_b(x)^{2/3}\bigr),
 \qquad C_0=\frac{2^{18}}{(v-u)u^2}.
 \label{pair:frequency-drift-bound}
\end{equation}
The constant is independent of $b,n,x$, and the threshold.
\end{lemma}

\begin{proof}
Write $V=\mathcal V_b(x)$.  For a finitely supported signed sequence $f$
with polynomial $P_f$, define
\[
 \|f\|_*^2=\E_h\left[
       \frac1{h^2}\sum_{a=1}^{h-1}|P_f(a/h)|^2\right].
\]
It is the Euclidean seminorm of a fixed linear map and obeys Minkowski's
inequality.  The individual pieces used below need not have total zero;
only the full error uses \eqref{pair:exact-fourier}.

Split the positive error into dyadic layers indexed by $L=1,2,4,\ldots$.
The layer is $x$ restricted to
$[b(L-1),b(2L-1))$.  The negative error is split into the corresponding
negative-axis layers of minus the complement.  A layer has $A$ active
$b$-chains, at most $L$ entries on each, and support length $bL$.  With
$\mu=AL/b$,
\begin{equation}
 \mu\le\min\{L,V/L\}.
 \label{pair:layer-mass}
\end{equation}
Indeed every active chain has $|\delta_r|\ge L$, so
$AL^2\le\sum_r\delta_r^2=bV$.  Empty layers can be omitted.

For $s=b$ or $b+1$, sortedness makes the layer on each $s$-chain an
interval.  In a positive layer, each nonempty interval begins within the
first $s$ positions of its spatial support; for a negative layer use the
last $s$ positions.  That strip meets at most $\lceil s/b\rceil\le2$
old blocks, each with at most $A$ relevant entries.  Thus there are at
most $2A$ nonempty $s$-chain intervals.  Cancelling their internal terms
in the layer polynomial $P$ gives
\begin{equation}
 |(1-e^{2\pi\mathrm i s\theta})P(\theta)|\le4A.
 \label{pair:endpoints}
\end{equation}

For each reduced denominator $q\ge2$, at least one of $b,b+1$ is not
divisible by $q$.  Choose such an $s$ independently of the numerator and
put $d=\gcd(s,q)<q$.  Multiplication by $s$ maps reduced numerators to
nonzero residues modulo $q/d$, with multiplicity at most $d$.  The
inequality
$\sin(\pi j/m)\ge2\min(j,m-j)/m$, together with
$\sum_{j\ge1}j^{-2}\le2$, shows that
$\sum_{j=1}^{m-1}\csc^2(\pi j/m)\le m^2$.
It follows from \eqref{pair:endpoints} that
\begin{equation}
 \sum_{\substack{1\le a<q\\(a,q)=1}}|P(a/q)|^2
       \le4A^2q^2.
 \label{pair:denominator-bound}
\end{equation}
This holds for every denominator, including those dividing $b$.

Put $D=2/((v-u)u^2)$.  The window contains at least $(v-u)b/2$ integers.
A reduced fraction $a/q$ occurs for at most $b/q$ of its denominators,
and every sampled $h$ is at least $ub$.  Consequently, for every $f$,
\begin{equation}
 \|f\|_*^2\le\frac{D}{b^2}
       \sum_{q=2}^{b}\frac1q
       \sum_{\substack{1\le a<q\\(a,q)=1}}|P_f(a/q)|^2.
 \label{pair:frequency-grouping}
\end{equation}

We also need a separated-sampling estimate that retains the support length.
If the coefficients of $P$ occupy $N$ consecutive positions, translation
of their indices does not change $|P|$.  Parseval then gives
$\|P'\|_2\le2\pi N\|P\|_2$.  For sample points separated on the circle
by at least $\eta$, take disjoint arcs of length $\eta$ centered at them.
At a sample, $|P|^2$ is bounded by its arc average plus the integral of
$|(|P|^2)'|$ on that arc.  Summation and Cauchy--Schwarz give
\begin{equation}
 \sum_{\text{samples}}|P|^2
   \le(\eta^{-1}+4\pi N)\sum_i|p_i|^2.
 \label{pair:sampling}
\end{equation}
Distinct reduced fractions with $Q<q\le2Q$ are separated by at least
$1/(4Q^2)$.  Since our layer has $N\le bL$ and
$\sum_i|p_i|^2\le AL$, its sum over such a shell is at most
$(4Q^2+4\pi bL)AL$.

Split \eqref{pair:frequency-grouping} at a number $Q_0$.
For denominators at most $Q_0$, \eqref{pair:denominator-bound} bounds the
contribution by $4D(A/b)^2Q_0^2$.  For the dyadic shells above $Q_0$,
use \eqref{pair:sampling}, $\sum Q\le2b$, and
$\sum 1/Q\le2/Q_0$.  Their contribution is at most
\begin{equation}
 8D\mu+\frac{8\pi D AL^2}{bQ_0}.
 \label{pair:high-denominators}
\end{equation}
Let $Q_*=L\mu^{-1/3}\ge1$.  If $Q_*\le b$, choose
$Q_0=\lceil Q_*\rceil\le2Q_*$.  The low part is at most
$16D\mu^{4/3}$ and the second term in
\eqref{pair:high-denominators} is at most $8\pi D\mu^{4/3}$.
If $Q_*>b$, use the low bound at all denominators.  It is at most
$4DA^2$, and $Q_*>b$ implies $A^2<\mu^{4/3}$.
Both cases, using $16+8\pi<42$, give
\begin{equation}
 \|\text{layer}\|_*^2\le48D(\mu+\mu^{4/3}).
 \label{pair:layer-norm}
\end{equation}

For each sign, split the geometric sums at $L=\sqrt V$ in
\eqref{pair:layer-mass}.  They satisfy
\[
 \sum_L\mu^{1/2}\le7V^{1/4},
 \qquad \sum_L\mu^{2/3}\le6V^{1/3}.
\]
For example the two tails have total constants at most
$2/(1-2^{-1/2})<7$ and $2/(1-2^{-2/3})<6$.
If $V<1$, only the decaying tail is needed.  Minkowski for the positive
and negative layers, followed by \eqref{pair:layer-norm}, now yields
\begin{align*}
 \|e\|_*&\le\sqrt{48D}(14V^{1/4}+12V^{1/3}),\\
 \E_h\mathcal V_h(S_hx)
 &\le48D(392V^{1/2}+288V^{2/3})\\
 &\le32640D(1+V^{2/3})
 \le C_0(1+V^{2/3}).
\end{align*}
Every layer sum for the finite input is finite; the infinite geometric
series only upper-bound it.  This proves the lemma.
\end{proof}

\subsection{The adjacent repair and the complete comparison budget}

The extra pass at $h-1$ renews the adjacent-sortedness hypothesis.  Its
effect on the state quantity is controlled by an exact binary identity.

\begin{lemma}[Deterministic change of scale]\label{pair:binary-bridge}
Let a binary state be $b$-sorted, and let a sequence of later complete
passes leave it $g$-sorted, where $1\le g\le b$.  Then
\begin{equation}
 Z_g\le\frac bg Z_b+\frac{b/g+1}{2\sqrt3}.
 \label{pair:binary-growth}
\end{equation}
In particular, after an $h$-pass followed by an $(h-1)$-pass, with $h\ge2$,
\begin{equation}
 Z_{h-1}\le2Z_h+1,
 \qquad \mathcal V_{h-1}\le8\mathcal V_h+2.
 \label{pair:adjacent-growth}
\end{equation}
\end{lemma}

\begin{proof}
Let $I$ count binary inversions, namely zeros preceding ones.  Relative
to the ideal mask, the sum of the physical positions of the ones has
increased by exactly $I$.  Summing this increase in the coordinates
\eqref{pair:height-state} gives
\[
 I=\frac{b^2}{2}\mathcal V_b+\sum_{r=0}^{b-1}r\delta_r.
\]
Center the coefficients $r$, use $\sum_r\delta_r=0$, and apply
Cauchy--Schwarz.  Since
$\sum_r(r-(b-1)/2)^2=b(b^2-1)/12$, we obtain
\begin{equation}
 \left|\frac{2I}{b^2}-Z_b^2\right|\le\frac{Z_b}{\sqrt3}.
 \label{pair:inversion-height}
\end{equation}
Put $a=1/(2\sqrt3)$.  Completing the square shows
\[
 Z_b\le\sqrt{2I/b^2+a^2}+a,
 \qquad \sqrt{2I/b^2+a^2}\le Z_b+a.
\]
Use the first inequality at the exit scale $g$, the second at the entrance
scale $b$, and the fact that $I$ cannot increase.  Because $b/g\ge1$,
\[
 \sqrt{2I_{\rm out}/g^2+a^2}
 \le\frac bg\sqrt{2I_{\rm in}/b^2+a^2}.
\]
This proves \eqref{pair:binary-growth}.  For $b=h$, $g=h-1$, the ratio
is at most two and the additive term is below one.  Squaring with
$(a+b)^2\le2a^2+2b^2$ proves the second assertion.
\end{proof}

For a $b$-sorted rank permutation define the average over its actual rank
cuts by
\begin{equation}
 w_b(A)=\frac1{n-1}\sum_{k=1}^{n-1}
                  Z_b\bigl(\mathbf1_{\{A<k\}}\bigr).
 \label{pair:rank-state}
\end{equation}
At each cut, the Hamming distance from the ideal mask is
$\sum_r|\delta_r|$, because both masks are sorted within each $b$-chain.
Summing the exact threshold identity for $|A_i-i|$ therefore gives
\begin{equation}
 F(A)=\sum_{k=1}^{n-1}\sum_{r=0}^{b-1}|\delta_r(k)|
      \le b(n-1)w_b(A).
 \label{pair:footrule-state}
\end{equation}

\begin{lemma}[One real adjacent pair]\label{pair:pair-cost-drift}
Suppose that $A$ is both $b$-sorted and $(b+1)$-sorted, and that
$b\ge\max\{4/u,2/(v-u),4\}$.  Choose $h$ uniformly on $\mathcal I_b$,
perform the two actual passes $h,h-1$, and put $g=h-1$.  For
$A'=S_gS_hA$ one has
\begin{align}
 \E_h w_g(A')&\le A_0\bigl(1+w_b(A)^{2/3}\bigr),
       &A_0&=2\sqrt{C_0}+1,\label{pair:rank-drift}\\
 C_h(A)+C_g(S_hA)&\le2n+\frac8u n w_b(A).
       &&\label{pair:pair-cost}
\end{align}
Moreover $A'$ is both $g$-sorted and $(g+1)$-sorted.
\end{lemma}

\begin{proof}
At a fixed cut, Lemma~\ref{pair:frequency-drift}, Jensen's inequality,
and Lemma~\ref{pair:binary-bridge} give
\[
 \E_h Z_g\le2\sqrt{C_0}\sqrt{1+Z_b^{4/3}}+1
       \le A_0(1+Z_b^{2/3}).
\]
The \emph{same} $h$ is used for all cuts.  Linearity of expectation and
concavity of $z^{2/3}$ when averaging over the cuts prove
\eqref{pair:rank-drift}.  This argument does not require the cuts to
be independent.  The second pass preserves the $h$-sortedness established
by the first, giving the stated exit condition.

Both passes are paid from the actual entrance footrule.  Indeed $h\ge ub$
and $g=h-1\ge ub/2$, while $F(S_hA)\le F(A)$.  Equations
\eqref{pair:comparison-bound} and \eqref{pair:footrule-state} bound their
sum by $2n+6nw_b(A)/u$, which is stronger than
\eqref{pair:pair-cost}.  This includes all stopping comparisons.
\end{proof}

\subsection{The input-independent schedule and its stopping rule}

Fix the integer cutoff
\begin{equation}
 B=\left\lceil\max\left\{\frac4u,\frac2{v-u},
                         \frac4{1-v},4\right\}\right\rceil.
 \label{pair:cutoff}
\end{equation}
Begin at the formal current scale $b=n$.  Whenever $b\ge B$, choose
$h$ uniformly from $\mathcal I_b$, append $h,h-1$, and replace $b$ by
$h-1$.  When $b<B$, append one and stop.  This describes a table using
only $n$ and random integers; it never inspects a key.

All intervals are nonempty.  At an active stage $h\ge4$ and $h<b$, so
both new gaps are strictly below the previous current scale and the second
is at least three.  The final gap one is therefore also strictly smaller.
At the beginning, every finite array is $n$-sorted and $(n+1)$-sorted
without executing those vacuous passes.  Lemma~\ref{pair:pair-cost-drift}
then proves the adjacent-sortedness invariant after every actual pair.
Initially each binary residue discrepancy at scale $n$ has absolute value
at most one, so $w_n(A)\le1$ for every input permutation.

\begin{proof}[Proof of Theorem~\ref{pair:distribution}]
Fix an arbitrary input permutation for the entire argument.  At every
active stage condition on its complete preceding gap history.  The current
array is then a fixed array satisfying the two sortedness conditions, and
the next draw has exactly the distribution required by
Lemma~\ref{pair:pair-cost-drift}.  Thus \eqref{pair:rank-drift} applies to
the true intermediate state.

There are at most
\[
 J_n\le\frac{\log n}{\log(1/v)}+2
\]
pairs, since the updated scale is at most $vb$.  Allow one additional slot
for the terminal gap-one pass.  In its slot, when $b<B$,
\eqref{pair:comparison-bound} and \eqref{pair:footrule-state} bound its
cost by $n+2Bn w_b(A)$.  After charging that terminal cost, set the
\emph{analytical} state to zero and pad all remaining slots by zero cost.
In particular, we do not retain an uncontrolled random state frozen at
its stopping time.

Let $W_j$ be this state at deterministic slot $j$.  At an active pair use
\eqref{pair:rank-drift}; at a terminal or padded transition the next state
is zero.  Jensen over the preceding histories yields
\[
 \E W_{j+1}\le A_0\bigl(1+(\E W_j)^{2/3}\bigr).
\]
Set $M=\max\{1,2A_0,(2A_0)^3\}$.  Since
$A_0(1+M^{2/3})\le M$ and $W_0\le1$, induction gives
$\E W_j\le M$ at every deterministic slot.  Both pair and terminal
costs in that slot are at most
\[
 L_0n(1+W_j),\qquad L_0=2+8/u+2B.
\]
Summing the deterministic slots proves
\[
 \E_H C(H,A)
 \le L_0n(1+M)\left(\frac{\log n}{\log(1/v)}+3\right)
 \le K_{u,v}n\log(2n)
\]
with, for example,
$K_{u,v}=L_0(1+M)(1/\log(1/v)+3/\log2)$.
This bound is independent of the fixed input, so the maximum in
\eqref{pair:distribution-bounds} is justified.  There are two passes per
pair and one terminal pass, giving the claimed pass bound, for example
with $D_{u,v}=5$.

For fixed rational $u,v$, every interval endpoint is computed by integer
arithmetic.  A uniform integer in a finite interval is generated by fair-bit
rejection with at most two expected trials.  There are $O_{u,v}(\log n)$
draws and all integers have $O(\log n)$ bits, giving the asserted expected
polynomial generation bound.  To enumerate the support, recursively branch
over every integer $h\in\mathcal I_b$, attach the rational transition
probability $1/|\mathcal I_b|$, and recurse at $h-1$.  The scale strictly
decreases, so this finite recursion enumerates complete tables and their
probabilities.  Its finiteness is not a claim of polynomial enumeration.
\end{proof}

\begin{corollary}[Any fixed logarithmic pass allowance]
\label{pair:any-coefficient}
For each $c>0$ there is an explicit input-independent finite-support
distribution with $\max_A\E_H C(H,A)=O_c(n\log(2n))$ such that every
support table has at most $c\log n$ passes for all sufficiently large $n$.
At least one fixed support table has the same uniform-input mean order.
\end{corollary}

\begin{proof}
Choose fixed rational $0<u<v<1$ with $2/\log(1/v)<c$.  The strict margin
absorbs the additive constant in Theorem~\ref{pair:distribution}.
Average the complete cost over the uniform input and over its finite
table support, and fix a table whose input mean is no greater than the
joint mean.  The information bound supplies the matching
$\Omega(n\log n)$ order.
\end{proof}

The comparison constant in this corollary is allowed to depend on $c$.
It neither gives $o(\log n)$ passes for one fixed mean constant nor
determines the best coefficient under a prescribed comparison budget.

\section{Coprime windows and uniform pass bounds}
\label{cop:section}
The adjacent construction suffices for every fixed logarithmic pass
coefficient. We now track the dependence on a shrinking window. Requiring
successive gaps to be coprime removes the resonant frequencies without
executing a second pass. To keep enough choices at every subsequent scale,
we also preserve a lower bound on $\varphi(b)/b$.
All the estimates below hold for each fixed input and condition on its
actual current state.

\subsection{An elementary uniform sieve}
Put $\rho(m)=\varphi(m)/m$, with $\rho(1)=1$, and fix $\delta=1/64$.
For $0<v\le1/2$, define
\[
 I(b,v)=[\lceil vb/2\rceil,\lfloor vb\rfloor]\cap\mathbb Z,
 \qquad
 S(b,v)=\{h\in I(b,v):(h,b)=1,\ \rho(h)\ge\delta\}.
\]
\begin{lemma}[Preserved candidate density]\label{cop:density}
If $\rho(b)\ge\delta$ and $b\ge 2^{10}\delta^{-2}v^{-2}$, then
\begin{equation}
 |S(b,v)|\ge\frac{\delta}{4}|I(b,v)|
             \ge\frac{\delta vb}{16}.                 \label{cop:density-eq}
\end{equation}
For every fixed rational $\eta>0$, the same conclusion holds above
$B_\eta(v)=\lceil C_\eta v^{-(1+\eta)}\rceil$, for an explicit
constant $C_\eta\ge4$ independent of $b,v,n$.
\end{lemma}
\begin{proof}
For any interval $I$ of $L$ positive integers at most $b$, we first prove
\begin{equation}
 \sum_{m\in I}\rho(m)^{-2}
       \le 10L+1024(1+\log b)^2.                         \label{cop:moment}
\end{equation}
Set $c_\ell=(2\ell-1)/(\ell-1)^2$ for primes $\ell$, and let $a$
be the squarefree-supported multiplicative function with $a(\ell)=c_\ell$.
Then $\rho(m)^{-2}=\sum_{d\mid m}a(d)$. Counting multiples gives the
upper bound $L\sum_d a(d)/d+\sum_{d\le b}a(d)$.
For $\ell\ge3$, $c_\ell\le4/\ell$ and
$\sum_{\ell\ge3}\ell^{-2}\le5/18$, so
$\sum_d a(d)/d\le(5/2)e^{10/9}<10$.
For completeness, the logarithmic remainder follows from the local identity
\[
 1+c_\ell z=(1-z/\ell)^{-2}
 \left[1+(c_\ell-2/\ell)z
 +(\ell^{-2}-2c_\ell/\ell)z^2+c_\ell\ell^{-2}z^3\right].
\]
Thus $a=t*r$ under divisor convolution, with $t(m)=\tau(m)/m$.
The absolute local sum for $r$ at $2$ is $13/2$; for $\ell\ge3$ it
is at most $1+16/\ell^2$. Therefore
$\sum_m|r(m)|\le(13/2)e^{40/9}<1024$, and
$\sum_{d\le b}a(d)\le1024(\sum_{j\le b}1/j)^2$.
This proves \eqref{cop:moment}.

M\"obius inversion counts at least $L\rho(b)-2^{\omega(b)}$ integers
coprime to $b$. Subtract every integer failing the totient condition,
whether or not it is coprime. By \eqref{cop:moment},
\begin{equation}
 |S|\ge\delta L-2^{\omega(b)}-10\delta^2L
                         -1024\delta^2(1+\log b)^2.       \label{cop:sieve}
\end{equation}
The elementary inequalities $2^{\omega(b)}\le2\sqrt b$ and
$(1+\log b)^2\le4\sqrt b$ hold for all $b\ge1$.
The first follows by separating primes $2,3$ and using $2\le\sqrt\ell$
for the others. If $b\ge2^{10}\delta^{-2}v^{-2}$, then $L\ge vb/4$.
The three subtractions in \eqref{cop:sieve}, relative to $\delta L$,
are at most $1/4$, $5/32$, and $1/8$, respectively. This proves
\eqref{cop:density-eq}.

For the sharper cutoff put $\epsilon=\eta/(1+\eta)$ and
\[
 D_\epsilon=\prod_{\substack{\ell\le2^{1/\epsilon}\\\ell\ \mathrm{prime}}}
                   \max(1,2\ell^{-\epsilon}).
\]
Separating these finitely many primes gives
$2^{\omega(b)}\le D_\epsilon b^\epsilon$, while
$(1+\log b)^2\le4\epsilon^{-2}b^\epsilon$.
It suffices in \eqref{cop:sieve} to require
\[
 b\ge\left[\frac{8(D_\epsilon+4096\delta^2/\epsilon^2)}
                       {\delta v}\right]^{1/(1-\epsilon)}.
\]
An integer upper bound for the constant part, enlarged to at least $4$,
defines $C_\eta$. It implies $vb\ge4$ and makes the combined error
involving $b^\epsilon$ at most $\delta L/2$; also $10\delta<1/4$.
This proves the second assertion, with constants allowed to grow as
$\eta\downarrow0$.
\end{proof}

The filters can be tested exactly by gcd and totient computations.
Enumerating the integers in the window and factoring by trial division
is polynomial in $n$ whenever $b<2n$. Uniform rejection accepts with
probability at least $\delta/4$. The sampling distribution depends only
on previous gaps, not on the keys.

\subsection{Removing the resonant projection}
Use the true binary state and $\mathcal V_b$ from
\eqref{pair:height-state}--\eqref{pair:binary-potential}.
\begin{lemma}[One-pass discrepancy bound]\label{cop:drift}
Suppose the current binary state is $b$-sorted, $\rho(b)\ge\delta$,
and \eqref{cop:density-eq} holds. If $h$ is uniform on $S(b,v)$, then
\begin{equation}
 \E_h\mathcal V_h\le
       2^{21}\delta^{-1}v^{-2}(1+\mathcal V_b^{2/3}).       \label{cop:V}
\end{equation}
No sortedness at a second gap is required.
\end{lemma}
\begin{proof}
Split the signed error into positive and negative dyadic layers, as in
the proof of Lemma~\ref{pair:frequency-drift}. A layer of depth
$L=1,2,4,\ldots$ has $A$ active $b$-chains, support in $bL$
consecutive positions, squared coefficient sum at most $AL$, and
$\mu=AL/b\le\min(L,\mathcal V_b/L)$.
Its Fourier polynomial $P$ satisfies
\[
 |(1-e^{2\pi\mathrm i b\theta})P(\theta)|\le2A,
\]
because each active chain has just two endpoints. For $q\nmid b$,
put $d=(b,q)$ and $m=q/d>1$. Expanding reduced numerators to all
nonzero residues modulo $m$ gives
\[
 \sum_{(a,q)=1}|P(a/q)|^2
 \le A^2 d\sum_{j=1}^{m-1}\csc^2(\pi j/m)
 =\frac{A^2}{3}(q^2/d-d)\le A^2q^2/3.
\]
Here the factor $d$ is the exact multiplicity of each residue.
For every sampled $h$, $(h,b)=1$ ensures that all reduced denominators
$q\ge2$ dividing $h$ satisfy $q\nmid b$. Thus there are no resonant
frequencies; the constant frequency of the complete error vanishes.

For a layer define its seminorm using the same nonzero output frequencies
and probabilities for $h$ as in \eqref{pair:exact-fourier}.
A reduced denominator $q$ appears in at most $vb/q$ possible targets.
Since $h\ge vb/2$ and $|S|\ge\delta vb/16$,
\begin{equation}
 \|P\|_*^2\le\frac{D}{b^2}
       \sum_{\substack{2\le q\le vb\\q\nmid b}}\frac1q
             \sum_{(a,q)=1}|P(a/q)|^2,
 \qquad D=\frac{64}{\delta v^2}.                         \label{cop:weight}
\end{equation}
Keeping the numerator $v$ in the multiplicity bound is essential here.
The low-denominator contribution through $Q_0$ is at most
$4D(A/b)^2Q_0^2$. The separated-sampling estimate proved in
Lemma~\ref{pair:frequency-drift}, with support length $bL$, bounds the
remaining dyadic blocks by
$8D\mu+8\pi D AL^2/(bQ_0)$.
Taking $Q_0$ between $L\mu^{-1/3}$ and twice that value gives
\[
 \|P\|_*^2\le48D(\mu+\mu^{4/3}).
\]
The split is at least $1$ since $\mu\le L$. If it exceeds $b$, the
all-low bound gives the same conclusion.
Minkowski on this single seminorm space, for both signs of the layers,
and the geometric sums
\[
 \sum_L\min(L,V/L)^{1/2}\le7V^{1/4},\qquad
 \sum_L\min(L,V/L)^{2/3}\le6V^{1/3}
\]
give $\E_h\mathcal V_h\le32640D(1+\mathcal V_b^{2/3})$.
Since $32640\cdot64<2^{21}$, this proves \eqref{cop:V}.
Individual layers need not have total zero; only their sum does.
The zero-frequency omission still defines a linear map on every layer,
which is why the use of Minkowski is valid.
\end{proof}

\subsection{A coprime terminal estimate}

For the actual rank state set
\[
 w_b=\frac1{n-1}\sum_{k=1}^{n-1}
               \sqrt{\mathcal V_b(x^{(k)})}.
\]
Threshold decomposition of the footrule gives
$F(A)=\sum_k\sum_r|\delta_{k,r}|\le b(n-1)w_b$.
Consequently a sampled pass costs at most $n+4nw_b/v$.
In addition to a first-moment drift, \eqref{cop:V} gives the useful
conditional $L^2$ bound
\begin{equation}
 \bigl(\E[w_h^2\mid\hbox{history}]\bigr)^{1/2}
       \le \frac{D_0}{v}(1+w_b^{2/3}),\qquad D_0=2^{14}.
                                                               \label{cop:L2}
\end{equation}
Indeed Minkowski first sums the $L^2(h)$ norms over the rank cuts;
then concavity averages $Z_k^{2/3}$, with $Z_k=\sqrt{\mathcal V_b(x^{(k)})}$.
Every cut uses the same sampled $h$. The constant is valid because
$\sqrt{2^{21}/\delta}<2^{14}$.

\begin{lemma}[Terminal displacement]\label{cop:frobenius}
If a rank array is sorted at two coprime positive gaps $b,h$, then
\[
 F(A)\le n(b-1)(h-1),\qquad C_1(A)\le n+2nbh.
\]
The gaps may include a formal gap at least $n$, whose sortedness is vacuous.
\end{lemma}
\begin{proof}
Put $G=(b-1)(h-1)$. Every integer $d\ge G$ is a nonnegative
combination of $b,h$: choose $j\in\{0,\ldots,h-1\}$ with
$jb\equiv d\pmod h$. Then $d-jb\ge-(h-1)>-h$, so this multiple
of $h$ is nonnegative. Composing the corresponding positive steps
shows that any two physical positions at distance at least $G$ are
ordered. All intermediate positions lie between the endpoints.
If $G=0$, the array is already sorted. Otherwise a key at position $i$
cannot have rank at least $i+G$: that would require at least $G$ smaller
keys to its right, all within the first $G-1$ positions there. The
leftward argument is identical. Thus each rank displacement is at most
$G$. If $G\ge n$, the bound is simply loose. Sum over keys and apply
\eqref{pair:comparison-bound}.
\end{proof}

For the rest of this section use the explicit cutoff
\begin{equation}
 B(v)=\lceil2^{19}v^{-3/2}\rceil\le2^{20}v^{-3/2}.
 \label{cop:cutoff-k}
\end{equation}
It satisfies Lemma~\ref{cop:density}. Indeed take $\epsilon=1/3$ there.
Then $D_\epsilon=16/210^{1/3}<3$ and
$4096\delta^2/\epsilon^2=9$. The sufficient cutoff is below
$(6144/v)^{3/2}<2^{19}v^{-3/2}$. Also $B(v)\ge4/v$.

Initialize $b_0$ to the least power of two at least $n$.
Every input is already $b_0$-sorted, $n\le b_0<2n$, $\rho(b_0)=1/2$,
and its height coordinates lie in $\{-1,0,1\}$, so $w_{b_0}\le1$.
No pass at $b_0$ is executed. While $b\ge B(v)$, sample $h$ uniformly
from $S(b,v)$, execute its ordinary pass, and set $b=h$. Append gap one
when the loop ends. The first actual gap obeys $h\le vb_0<n$;
all loop gaps are at least two and strictly decrease. The table is legal
and depends on no input keys.

If the loop is nonempty, let $h<B(v)$ be its last gap and $b$ its
predecessor, possibly the formal initial gap. Since $h\ge vb/2$,
$b<2B(v)/v$. Preservation of sortedness and Lemma~\ref{cop:frobenius}
give the pathwise final-pass bound
\begin{equation}
 C_{\rm final}\le n+4nB(v)^2/v\le2^{43}nv^{-4}.
 \label{cop:terminal-k}
\end{equation}
If the loop is empty, $n\le b_0<B(v)$ and insertion costs at most
$n^2<nB(v)$, also covered by this estimate.

For use with a random entrance state, we retain an $L^2$ invariant.
Let $W_t$ denote the actual $w$ before a possible sampled slot, and
set later states to zero once sampling ends. From \eqref{cop:L2},
Minkowski and concavity imply
\[
 \E W_{t+1}^2\le D_0^2v^{-2}
                  \bigl(1+(\E W_t^2)^{1/3}\bigr)^2.
\]
Consequently, whenever the entrance has second moment at most $M^2$,
\begin{equation}
 \E W_t^2\le M^2,\quad \E W_t\le M,\qquad
 M=(4D_0/v)^3.\label{cop:moments}
\end{equation}
At the boundary the square root of the update is at most
$17D_0^3v^{-3}<M$. Absorption decreases the bound.
Each sampled slot therefore has expected complete cost at most
$n+4nM/v\le2^{51}nv^{-4}$. Final-pass costs are charged separately
by \eqref{cop:terminal-k}, before discarding the actual final state.

\begin{theorem}[A pointwise randomized pass bound]\label{cop:uniform}
For every $n\ge2$ and integer $p\ge1$, an explicit input-independent
distribution on legal tables of at most $p$ passes satisfies
\begin{equation}
 \max_A\E_H C(H,A)\le2^{58}np\,n^{4/(p+1/2)}.
 \label{cop:uniform-bound}
\end{equation}
It has an expected polynomial-time generator. For $p=O(\log n)$,
a deterministic table with this uniform-input mean bound plus two can
be constructed in $\exp(n^{2/3+o(1)})$ time and polynomial space.
\end{theorem}
\begin{proof}
Choose the least integer $a\ge1$ such that $2n\le2^{a(p+1/2)}$,
and put $v=2^{-a}$. After $p-1$ possible sampled passes,
\[
 b\le b_0v^{p-1}<2nv^{p-1}\le v^{-3/2}<B(v).
\]
Thus there are at most $p-1$ sampled passes followed by one final pass.
The entrance bound $w_{b_0}\le1$ permits \eqref{cop:moments} for every
fixed original input. Adding the sampled and final charges yields
$2^{51}npv^{-4}$. Minimality of $a$ gives
\[
 v^{-4}\le16(2n)^{4/(p+1/2)}\le2^7n^{4/(p+1/2)},
\]
which proves \eqref{cop:uniform-bound}, including an empty loop and $p=1$.

The parameter inequality is tested exactly by
$(2n)^2\le2^{a(2p+1)}$; compare bit lengths before forming powers if
$p$ has a long encoding. The cutoff is the ceiling square root of
$2^{38+3a}$. Candidate enumeration, trial division and exact uniform
sampling require expected polynomial work in numerical $n$.
There are at most $O(\log n)$ actual stages. For $p=O(\log n)$ the
support has at most $n^p$ branches, so Theorem~\ref{prg:extract}
gives the asserted deterministic mean guarantee.
\end{proof}

This theorem applies to each fixed input before the table is drawn.
The deterministic extracted table is guaranteed only on uniform inputs.
The mean construction in the next section improves the exponent by using
the original uniform input during its preparation.

\subsection{The classical comparison coefficient lower bound}
Define
\[
 A_p(n)=\min_{|H|\le p}\overline C(H),\qquad
 K_*(c)=\limsup_{n\to\infty}
       \frac{A_{\lfloor c\log n\rfloor}(n)}{n\log n}.
\]
Only sufficiently large $n$ with positive budget enter this definition.
\begin{proposition}\label{cop:K}
There is an absolute $a_*>0$ such that, for $0<c\le1$,
\begin{equation}
 K_*(c)\ge a_*ce^{1/c}.\label{cop:lower-coefficient}
\end{equation}
\end{proposition}
\begin{proof}

We spell out the counting argument to avoid charging $n$ comparisons
to a pass whose gap is almost $n$. Index each key by its final rank.
For each key and each executed pass record its nonnegative number of
left shifts in that chain, equal to its number of larger predecessors
at the entrance. The exit identifies the key set of every chain.
Within each such set, process keys from largest to smallest, placing
each key after exactly its recorded number of larger keys in the
currently reconstructed list. This uniquely reconstructs the entrance
order. Applied backwards through the fixed table, the records encode
the input injectively. Pad to $np$ coordinates if fewer passes are used.
The sum of the coordinates counts successful comparisons, and is at most
the full comparison count.

If the mean is $M_0$, at least $n!/2$ inputs have at most $2M_0$
comparisons. Stars and bars, $n!\ge(n/e)^n$, and
$\binom{x+d}{d}\le[e(1+x/d)]^d$ give
\begin{equation}
 1+\frac{2M_0}{np}
   \ge e^{-1}(n/e)^{1/p}2^{-1/(np)}.                    \label{cop:counting}
\end{equation}
Together with $M_0\ge\log_2(n!)$, this implies
$M_0\ge a_*npn^{1/p}$ for $1\le p\le\log n$ with an absolute
$a_*>0$. One may take $a_*=1/(4e^4)$: if $n^{1/p}\ge e^4$ use
\eqref{cop:counting}; otherwise use
$\log_2(n!)\ge(n/4)\log n$ (checking $n=2,3$ directly).
Set $p=\lfloor c\log n\rfloor$ and pass to the limit to obtain the
lower bound in \eqref{cop:lower-coefficient}. This is the classical
Jiang--Li--Vit\'anyi encoding principle with the actual stopping-comparison
convention made explicit, not a new asymptotic lower bound.

\end{proof}
The bound is recalled to compare resources under the same cost convention;
it is not a new lower bound. The next section proves the upper coefficient
$O(ce^{3/c})$, leaving the two exponent constants unmatched.

\section{Prime preparation and an improved average-case tradeoff}
\label{hyb:section}

The coprime construction applies to each input fixed in advance.  We now
use the uniform input distribution during an initial preparation and obtain
a stronger mean bound.  The preparation and the suffix use one common,
input-independent table.  Every comparison made by either part is charged.
This section proves Theorem~\ref{main:hybrid}, including its explicit
generator and deterministic extraction guarantee.

\begin{theorem}[Uniform average-case pass bound]\label{hyb:uniform}
Put $q_n=\lceil\log_2(2n)\rceil$.  There is an absolute constant $C$ such
that, for every $n\ge2$ and integer $p\ge1$, an explicit input-independent
finite-support distribution on legal tables $H$ satisfies
\begin{equation}
 |H|\le p\quad\hbox{on every support branch},\qquad
 \E_{H,\Pi}C(H,\Pi)
 \le Cnp\,(n^3q_n)^{1/(p+3/2)},
 \label{hyb:uniform-bound}
\end{equation}
where $\Pi$ is the original uniform rank permutation.  The distribution
has an expected polynomial-time generator.  A fixed table has the same
uniform-input mean bound.  For $p=O(\log n)$, a deterministic table with
this bound plus two can be constructed in
$\exp(n^{2/3+o(1)})$ time and polynomial space.
\end{theorem}

The expectation in \eqref{hyb:uniform-bound} is over both the table and
the uniform input.  We do not assert this stronger bound for every fixed
input.  The deterministic conclusion likewise concerns the uniform mean.

\begin{corollary}[Logarithmic pass budgets]\label{hyb:coefficient}
With $K_*(c)$ as defined in Section~\ref{cop:section}, there are absolute
constants $a,C>0$ such that, for every fixed $0<c\le1$,
\begin{equation}
 a c e^{1/c}\le K_*(c)\le Cc e^{3/c}.
 \label{hyb:coefficient-bound}
\end{equation}
The upper bound admits the deterministic construction in
Theorem~\ref{hyb:uniform}.  The exponent constants in the two bounds
remain different.
\end{corollary}

\subsection{Uncertainty of the actual uniform-input prefix}

Fix a complete-pass prefix $\mathcal P$, and apply it to independent
Bernoulli($t$) bits $X_0,\ldots,X_{n-1}$, where a one denotes a low key.
Write $Y=\mathcal PX$, $K=\sum_iX_i=\sum_iY_i$, and
\[
 f_i=\E Y_i,\qquad U_{\mathcal P}(t)=\sum_i f_i(1-f_i).
\]
For a proposed gap $g$, let
\[
 N_r=\sum_{i\equiv r\pmod g}Y_i,\qquad
 T_g=\sum_{r=0}^{g-1}\Var(N_r),\qquad
 \Gamma_g=\E\left\|N-\frac K g\mathbf1
                    -\E\left(N-\frac K g\mathbf1\right)\right\|_2^2.
\]
Here $T_g$ is the raw count-variance trace, whereas $\Gamma_g$ removes
the random common-average component.  Orthogonal projection gives
\begin{equation}
 T_g=\Gamma_g+\frac{nt(1-t)}g,
 \qquad 0\le\Gamma_g\le T_g.
 \label{hyb:raw-centered}
\end{equation}
These quantities are defined from the original product input; the current
chain counts are not assumed independent.

\begin{lemma}[Marginals, association, and chain uncertainty]
\label{hyb:basic-uncertainty}
For every fixed prefix, $f_0,\ldots,f_{n-1}$ is nonincreasing and
\begin{equation}
 \Cov(Y_i,Y_j)\ge0,\qquad
 \sum_{i,j}\Cov(Y_i,Y_j)=nt(1-t)\le n/4.
 \label{hyb:positive-mass}
\end{equation}
After a complete $g$-pass,
\begin{equation}
 U_{S_g\mathcal P}(t)\le\sqrt{gT_g/2}.
 \label{hyb:gini}
\end{equation}
\end{lemma}
\begin{proof}
Every output bit of a complete binary chain sort is the indicator that
its chain count exceeds a specified integer.  It is therefore an
increasing function of the entrance bits.  Composing passes makes each
$Y_i$ an increasing function of the original independent bits.  Increasing
functions of independent bits have nonnegative covariance: condition on
the last bit, use induction for the conditional covariance, and note that
the two conditional means are increasing functions of that bit.  Count
conservation gives the sum in \eqref{hyb:positive-mass}.

For physical monotonicity, let $Rx$ be the right cyclic rotation of an
$n$-bit vector.  On $n+1$ positions,
\[
 (Rx,0)\le(1,x)
\]
coordinatewise.  Apply the same fixed list of complete binary passes to
both sides.  A leading one and a trailing zero remain pinned.  Deleting
the pinned endpoint commutes with each pass on the remaining positions;
for a leading endpoint the residue labels are merely shifted.  Monotonicity
of the passes consequently gives
\[
 (\mathcal P(Rx),0)\le(1,\mathcal Px).
\]
The original product law is rotation invariant.  Taking expectations at
positions $1,\ldots,n-1$ proves $f_i\le f_{i-1}$.  The argument uses the
given list as an operator on both lengths; it assumes no input-dependent
choice of that list.

Finally, for a single entrance chain count $N_r$ and an independent copy
$N_r'$, its sorted one-probabilities satisfy
\[
 \sum_{j\ge0}\Pr(N_r>j)\Pr(N_r\le j)
   =\tfrac12\E|N_r-N_r'|
   \le\sqrt{\Var(N_r)/2}.
\]
The identity counts the integer levels between the two counts.  Summing
over chains and using Cauchy--Schwarz proves \eqref{hyb:gini}.  Independence
is needed only between the two copies of a single count, not between
different actual chains.
\end{proof}

\begin{lemma}[Uniform-input cost and quadratic bridges]\label{hyb:bridges}
For a fixed prefix $\mathcal P$,
\begin{align}
 \E_\Pi F(\mathcal P\Pi)
   &\le4(n+1)\int_0^1U_{\mathcal P}(t)\,dt,
       \label{hyb:footrule}\\
 \E_\Pi\Qsq(S_g\mathcal P\Pi)
   &\le(n+1)\left[g\int_0^1\Gamma_g(t)\,dt+\frac{3g^2}{4}\right].
       \label{hyb:quadratic}
\end{align}
The same statements may be averaged over a prefix distribution sampled
independently of the input.
\end{lemma}
\begin{proof}
Let $I_\ell$ be the ideal mask of $\ell$ initial ones.  By
Lemma~\ref{hyb:basic-uncertainty}, the indices with $f_i\ge1/2$ form an
initial segment, say of length $\ell$.  Hamming distance therefore satisfies
\[
 \E\|Y-I_\ell\|_1
   =\sum_i\min(f_i,1-f_i)\le2U_{\mathcal P}(t).
\]
Pathwise, $|K-\ell|\le\|Y-I_\ell\|_1$ and
$\|I_K-I_\ell\|_1=|K-\ell|$.  The triangle inequality gives
\begin{equation}
 \E\|Y-I_K\|_1\le4U_{\mathcal P}(t).
 \label{hyb:median-cut}
\end{equation}
For any rank permutation $A$, counting the integer thresholds between
each position and its current rank gives
\[
 F(A)=\sum_{k=0}^n\|\mathbf1\{A<k\}-I_k\|_1.
\]
Conditional on $K=k$, the original Bernoulli word is a uniform $k$-subset.
Thresholding commutes with every complete pass, and
\begin{equation}
 \int_0^1\binom nk t^k(1-t)^{n-k}\,dt=\frac1{n+1}.
 \label{hyb:beta}
\end{equation}
Integration of \eqref{hyb:median-cut} proves \eqref{hyb:footrule}.

For the quadratic statement define the excess area
\[
 \mathcal A(Y)=\sum_i iY_i-\frac{K(K-1)}2.
\]
It is the binary inversion count.  Put $M_r=N_r-K/g$.  Summing the one
positions in each sorted $g$-chain gives exactly
\begin{equation}
 \mathcal A(S_gY)=\frac g2\sum_r M_r^2
       +\sum_r\left(r-\frac{g-1}2\right)M_r.
 \label{hyb:area}
\end{equation}
Indeed the sum of positions is
$\sum_r[rN_r+gN_r(N_r-1)/2]$; substitute $N_r=M_r+K/g$ and use
$\sum_rM_r=0$.  All terms depending only on the random $K$ cancel.

A nonincreasing vector in $[0,1]^n$ is a convex combination of ideal
prefix masks, including the empty mask.  For a mask of length $k$, its
residue-count contrast has squared norm $s(1-s/g)\le g/4$, where
$s=k\bmod g$, and coordinate magnitudes at most one.  By linearity of
the contrast and convexity,
\[
 \|\E M\|_2^2\le g/4,\qquad |\E M_r|\le1.
\]
Taking expectations in \eqref{hyb:area}, and using
$\sum_r|r-(g-1)/2|\le g^2/4$, yields
\[
 \E\mathcal A(S_gY)\le(g/2)\Gamma_g+3g^2/8.
\]
The exact rank identity is
\begin{equation}
 \Qsq(A)=2\sum_{k=0}^n\mathcal A(\mathbf1\{A<k\}).
 \label{hyb:rank-area}
\end{equation}
To check it, the sum of the areas equals
$\sum_i i^2-\sum_i iA_i$, and $\sum_iA_i^2=\sum_i i^2$.
Combine \eqref{hyb:rank-area} with \eqref{hyb:beta} to prove
\eqref{hyb:quadratic}.  All arguments first fix the prefix.  Averaging
its independent sampling afterward proves the final assertion.
\end{proof}

\subsection{Prime windows and their actual covariance}

We include the elementary prime estimate with an explicit threshold.
It is a classical binomial-coefficient argument, not a new
number-theoretic assertion.

\begin{lemma}[Primes in a dyadic interval]\label{hyb:primes}
For every integer $H\ge2^{32}$, the interval $[H,2H)$ contains at least
$H/(8\log H)$ primes.
\end{lemma}
\begin{proof}
Write $\theta(x)=\sum_{\ell\le x,\ \ell\ \mathrm{prime}}\log\ell$.
For an integer $N\ge2$, every prime in $(\lfloor N/2\rfloor,N]$ divides
$\binom N{\lfloor N/2\rfloor}$, except possibly $\lceil N/2\rceil$
when $N$ is odd.  Thus
\[
 \theta(N)-\theta(\lfloor N/2\rfloor)\le N\log2+\log N.
\]
Iteration by integer halving, followed by $\lfloor x\rfloor\le x$, gives
for real $x\ge2$
\begin{equation}
 \theta(x)\le2x\log2+\frac{(\log x)^2}{\log2}\le4x.
 \label{hyb:theta-upper}
\end{equation}
For the last inequality, $(\log x)^2\le x$ on $x\ge2$, and
$2\log2+1/\log2<4$.

For an integer $m\ge3$,
$\log\binom{2m}m\ge2m\log2-\log(2m+1)$.  Legendre's formula has
terms $\lfloor2m/\ell^j\rfloor-2\lfloor m/\ell^j\rfloor$, each zero
or one.  For $j=1$ the term vanishes when $2m/3<\ell\le m$.
For $j\ge2$, use \eqref{hyb:theta-upper} at $(2m)^{1/j}$.
There are at most $\log_2(2m)$ such terms, each at most $4\sqrt{2m}$.
It follows that
\[
 \theta(2m)-\theta(m)
 \ge\tfrac23m\log2-E_m,
\]
where the following conservative error suffices:
\[
 E_m=\log(2m+1)+\frac{(\log(2m))^2}{\log2}
                       +4\sqrt{2m}\log_2(2m).
\]
Put $u=\log_2m\ge32$.  The last term divided by $m$ is at most
$6(u+1)2^{-u/2}\le198/65536<1/256$.  The other two terms divided
by $m$ are at most $(u+2)^2/2^u\le34^2/2^{32}<1/256$.
Both bounding functions decrease for $u\ge32$, as their logarithmic
derivatives show.  Hence $E_m<m/128$ and
$\theta(2m)-\theta(m)>m/4$.
Set $m=H$.  The endpoint $2H$ is composite, so these primes belong to
$[H,2H)$.  Divide by $\log(2H)\le2\log H$ to obtain the claim.
\end{proof}

\begin{lemma}[A prime collision bound]\label{hyb:prime-collision}
Let $H\ge2^{32}$ and let $g$ be uniform among the primes in $[H,2H)$,
independently of the input.  For every fixed true entrance prefix,
\begin{align}
 \E_g T_g&\le U_{\mathcal P}(t)+\frac{2nq_n}{H},
       \label{hyb:prime-trace}\\
 \E_g U_{S_g\mathcal P}(t)
       &\le\sqrt{HU_{\mathcal P}(t)+2nq_n}.
       \label{hyb:prime-recurrence}
\end{align}
If the entrance prefix is random and independent of the input, the
right side of \eqref{hyb:prime-recurrence} may replace $U_{\mathcal P}$
by its history average.
\end{lemma}
\begin{proof}
A positive integer distance $d<n$ has at most $\log n/\log H$ distinct
prime divisors at least $H$, since their product divides $d$.
Lemma~\ref{hyb:primes} therefore gives
\[
 \Pr_g(g\mid d)\le8\log n/H.
\]
In the expansion
$T_g=\sum_{i,j:\,g\mid i-j}\Cov(Y_i,Y_j)$, the diagonal sum is $U$.
The other covariances are nonnegative and sum to at most $n/4$ by
\eqref{hyb:positive-mass}.  This proves \eqref{hyb:prime-trace}, using
$\log n\le q_n$.  Since $g<2H$, \eqref{hyb:gini} and Jensen give
\eqref{hyb:prime-recurrence}.  For a random history, condition first on
its complete value, apply the fixed-prefix statement, and use Jensen
once more.  No association or independence is asserted after mixing
different histories.
\end{proof}

\begin{proposition}[Preparation and its genuine entrance state]
\label{hyb:preparation}
Let $a\ge16$, $r\ge1$, and define
\[
 L=\sqrt a,\quad P_i=L^i,\quad S_i=n/P_i,\quad
 x_i=\frac{n}{8aL^{i-1}},\quad H_i=\lceil x_i\rceil.
\]
Suppose
\begin{equation}
 8q_na^r\le n,\quad x_r\ge2^{32},\quad
 2H_1-1<n,\quad 2H_{i+1}-1<H_i\ (i<r).
 \label{hyb:prep-gates}
\end{equation}
At stage $i$ sample uniformly among the primes in $[H_i,2H_i)$ and
execute that pass.  This is a legal preparation, and
\begin{align}
 \E C_{\rm prep}&\le rn+64(n+1)ra,
       \label{hyb:prep-cost}\\
 \E\Qsq(A_{\rm out})&\le(n+1)(48a+3)H_r^2.
       \label{hyb:prep-square}
\end{align}
If $b$ is the last actual prime gap, then $\rho(b)\ge1/2$ and
\begin{equation}
 \E w(A_{\rm out},b)^2\le310a.
 \label{hyb:entrance-L2}
\end{equation}
Expectations include the original uniform input and all preparation gaps.
\end{proposition}
\begin{proof}
At every threshold let $B_i$ be the uncertainty averaged over the first
$i$ gap choices.  Initially $B_0\le n=S_0$.  The product gate holds at
every earlier stage because $a>1$.  Also $H_i\le2x_i=S_{i-1}/(4a)$.
Lemma~\ref{hyb:prime-collision} consequently gives, by induction,
\[
 B_i^2\le H_iS_{i-1}+2nq_n
       \le\frac{S_{i-1}^2}{4a}+\frac{S_{i-1}^2}{4a}
       \le S_i^2.
\]
This bound is uniform in the threshold.  Equation~\eqref{hyb:footrule}
and the complete comparison bound \eqref{pair:comparison-bound} charge
stage $i$ by
\[
 n+\frac{8(n+1)S_{i-1}}{H_i}\le n+64(n+1)a.
\]
Summation proves \eqref{hyb:prep-cost}.

For the final stage, average \eqref{hyb:quadratic}, use
$\Gamma_g\le T_g$, $g<2H_r$, and \eqref{hyb:prime-trace}.  The result is
\[
 \E\Qsq(A_{\rm out})
 \le(n+1)\left[2H_rS_{r-1}+4nq_n+3H_r^2\right].
\]
The definitions and the product gate imply
$S_{r-1}/H_r\le8a$ and $nq_n/H_r^2\le8a$, proving
\eqref{hyb:prep-square}.

To verify \eqref{hyb:entrance-L2}, let $I_k$ be the binary inversion
count of rank cut $k$.  The exact identity and completed-square estimate
in \eqref{pair:inversion-height} give
\[
 Z_{b,k}\le\frac{\sqrt{2I_k}}b+\frac1{\sqrt3}.
\]
Since \eqref{hyb:rank-area} says $\sum_k I_k=\Qsq/2$, averaging cuts
and applying Cauchy yields
\[
 w\le\sqrt{\frac{\Qsq}{(n-1)b^2}}+\frac1{\sqrt3},
 \qquad
 w^2\le\frac{2\Qsq}{(n-1)b^2}+\frac23.
\]
The random last gap always satisfies $b\ge H_r$.  Therefore its joint
mean square is at most
$2(n+1)(48a+3)/(n-1)+2/3\le310a$.  This calculation neither conditions
on a favorable last gap nor changes the original input law.
\end{proof}

\subsection{A short coprime tail and its final insertion}

We retain $\delta=1/64$, $S(b,v)$, and the explicit cutoff
$B(v)=\lceil2^{19}v^{-3/2}\rceil$ from \eqref{cop:cutoff-k}.
Its proof already verifies the candidate density for this smaller cutoff.
Starting from a $b$-sorted state with $\rho(b)\ge\delta$, sample from
$S(b,v)$ while $b\ge B(v)$, and append gap one when the scale falls
below the cutoff.  For every branch with a nonempty sampled tail,
Lemma~\ref{cop:frobenius} and \eqref{cop:terminal-k} give the pathwise
final-pass bound $O(nv^{-4})$.  Their argument uses only the two actual
last scales and applies to this arbitrary entrance as well.  We pay the
empty-tail branch separately below.

\begin{proposition}[The complete finite-parameter hybrid]\label{hyb:finite}
Let $r\ge1$, $k\ge0$, $0<v\le1/2$, and $a=v^{-4}$.  Suppose
\eqref{hyb:prep-gates} holds and
\begin{equation}
 2n v^{2(r+1)+k+3/2}\le1.
 \label{hyb:termination-gate}
\end{equation}
Execute the preparation of Proposition~\ref{hyb:preparation}, followed
by the preceding coprime tail.  The resulting complete table has at
most $r+k+1$ passes and
\begin{equation}
 \E_{H,\Pi}C(H,\Pi)\le Cn(r+k+1)a
 \label{hyb:finite-cost}
\end{equation}
for an absolute constant $C$.
\end{proposition}
\begin{proof}
The preparation costs $O(nra)$.  Its last actual prime gap satisfies
\[
 b<2H_r\le4x_r=\frac n2v^{2(r+1)}.
\]
After $k$ tail choices the scale would be at most
$(n/2)v^{2(r+1)+k}\le v^{-3/2}/4<B(v)$, by
\eqref{hyb:termination-gate}.  Thus there cannot be a $(k+1)$st sampled
tail pass.  It may already start below the cutoff.  Every sampled tail
gap is at least two, smaller than its predecessor, and satisfies the
totient invariant.  The final gap one is legal.

Let $D_0=2^{14}$ be the constant in \eqref{cop:L2}, and put
$M=(4D_0/v)^3$.  The preparation entrance satisfies
$\E w^2\le310v^{-4}\le M^2$ by \eqref{hyb:entrance-L2}.
The conditional inequality \eqref{cop:L2}, followed by Jensen, preserves
this mean-square bound at every deterministic tail slot, exactly as in
\eqref{cop:moments}.  Condition on the entire actual entrance history
at each application; the outer expectation includes both that history
and the same original uniform input.  Each sampled pass therefore costs
at most $n+4nM/v=O(nv^{-4})$.  There are at most $k$ such slots.
After termination, padding by zero charges does not add actual passes.

On branches with a sampled tail predecessor,
\eqref{cop:terminal-k} pays the final insertion by $O(na)$.
On the empty-tail event, the entrance scale is below $B(v)$, so its
final cost is at most $n+2nB(v)w_{\rm entry}$.  Cauchy on the
\emph{unconditional} preparation law bounds this event's expected
contribution by
\[
 n+2nB(v)\sqrt{310a}=O(nv^{-7/2})=O(na).
\]
Adding both terminal branches, the sampled tail costs, and the preparation
cost proves \eqref{hyb:finite-cost}.  In particular the empty-tail branch
is not assigned a nonexistent pair of coprime tail gaps.
\end{proof}

\subsection{An exact choice of all parameters}

Set $n_0=2^{256}$.  For now assume
\begin{equation}
 n\ge n_0,\qquad 2\le p\le\frac{\log n}{16}.
 \label{hyb:main-range}
\end{equation}
Write $N=\log n$, $Q=\log(8q_n)$, and set
\begin{align}
 Y&=3N+Q+4\log2,&
 r_*&=\frac{(p+5/2)(N-Q)}Y,& r&=\lfloor r_*\rfloor,
       \label{hyb:r-choice}\\
 k&=p-r-1,& D&=p+r+5/2,&
 v&=(2n)^{-1/D},\qquad a=v^{-4}.
       \label{hyb:parameters}
\end{align}
The proof will implement these parameters by integer comparisons, without
an oracle for logarithms or algebraic numbers.

\begin{lemma}[All finite gates and the resulting exponent]
\label{hyb:parameters-valid}
In \eqref{hyb:main-range}, $1\le r\le p-1$, $k\ge0$, $0<v\le1/2$,
and all hypotheses of Proposition~\ref{hyb:finite} hold.  Moreover
\begin{equation}
 a\le(128n^3q_n)^{1/(p+3/2)}.
 \label{hyb:allocation-bound}
\end{equation}
\end{lemma}
\begin{proof}
For $N\ge256\log2$, one has $q_n\le2N$ and the conservative bounds
\begin{equation}
 Q\le\log(16N)\le N/8,
 \qquad 4\log2\le N/32.
 \label{hyb:log-bounds}
\end{equation}
The logarithmic inequality holds at $256\log2$ and its margin increases
thereafter because $1/8-1/N>0$.  Equations~\eqref{hyb:log-bounds} imply
$r_*>1$ for $p\ge2$.  Also $r_*<(p+5/2)/3<p$, so
$1\le r\le p-1$.

The product gate $8q_na^r\le n$ is exactly
\[
 4r(N+\log2)\le(p+r+5/2)(N-Q),
\]
or $r\le r_*$.  Furthermore
$D\le2p+3/2\le N/8+3/2\le N/4$.  Hence
$\log(1/v)=(N+\log2)/D\ge4$, so $v\le1/2$ and $a\ge16$.

For the prime threshold, $p\ge2$ and $r\ge1$ give $D\ge11/2$ and
$a\le(2n)^{8/11}$.  The product gate implies
\[
 x_r=\frac{n}{8\sqrt a P_r}
 \ge\frac{\sqrt{nq_n}}{\sqrt8\sqrt a}
 \ge2^{-41/22}n^{3/22}\sqrt{q_n}>2^{33}.
\]
The final inequality holds at $n\ge2^{256}$ even after discarding
$\sqrt{q_n}$.  Thus all ideal endpoints exceed $2^{32}$.
Their successive ratio is $1/\sqrt a\le1/4$, so
\[
 2\lceil x_{i+1}\rceil-1\le x_i/2+1<x_i\le\lceil x_i\rceil.
\]
Also $x_1=n/(8a)\le n/128$ gives $2H_1-1<n$.
This verifies every condition in \eqref{hyb:prep-gates}.
Finally $2(r+1)+k+3/2=D$ and $2nv^D=1$, proving the termination gate.

Since $r\ge r_*-1$,
\[
 D\ge\frac{4(N+\log2)(p+5/2)}Y-1,
\]
and consequently
\[
 \log a\le
 \frac{Y}{p+5/2-Y/[4(N+\log2)]}
 \le\frac{Y}{p+3/2}.
\]
The last inequality uses $N\ge Q$, which gives $Y\le4(N+\log2)$.
Since $e^Y=128n^3q_n$, this proves \eqref{hyb:allocation-bound}.
\end{proof}

Here is the exact implementation of the parameter choice.  Choose $r$
as the largest integer in $\{0,\ldots,p-1\}$ satisfying
\begin{equation}
 (2n)^{8r}(8q_n)^{2p+2r+5}\le n^{2p+2r+5}.
 \label{hyb:integer-gate}
\end{equation}
Taking logarithms shows that this is precisely $\lfloor r_*\rfloor$
in the main range.  The condition is monotone in $r$.  Put
$d=2p+2r+5$.  Then $v=(2n)^{-2/d}$ and
\[
 x_i=\frac{n}{8(2n)^{(4i+4)/d}}.
\]
The required $H_i$ is the least positive integer $H$ satisfying
\begin{equation}
 (8H)^d(2n)^{4i+4}\ge n^d.
 \label{hyb:integer-endpoint}
\end{equation}
Window endpoints $\lceil vb/2\rceil$, $\lfloor vb\rfloor$, and
$B(v)=\lceil2^{19}(2n)^{3/d}\rceil$ are obtained by the same type of
integer-power comparison.  All integer powers have $O(\log^2 n)$ bits
in \eqref{hyb:main-range}.  Thus the algebraic sampling ratio introduces
no nonconstructive real comparison.  Prime candidates can be enumerated
by trial division, and coprime candidates by gcd and totient computation.
Exact uniform selection from the finite lists uses expected polynomial
time, with rational branch probabilities.

\begin{proof}[Proof of Theorem~\ref{hyb:uniform}]
In the main range, Proposition~\ref{hyb:finite} and
Lemma~\ref{hyb:parameters-valid} give at most $r+k+1=p$ passes and
the bound \eqref{hyb:uniform-bound}; the factor
$128^{1/(p+3/2)}$ is absorbed in one absolute constant.

For the actual algorithm, first use $(1)$ if $p=1$ or $n<n_0$.
When $p=1$, insertion costs $O(n^2)$, whereas
$(n^3q_n)^{1/(1+3/2)}\ge n^{6/5}$.  When $n<n_0$, its cost is at
most $n^2\le n_0 n$, and the target bound is at least $np\ge n$.
One absolute enlargement of the constant covers both cases.

Otherwise enter the main construction only when $2^{32p}\le n$.
Implement this test as $32p\le\operatorname{bit\_length}(n)-1$;
no enormous power is formed if $p$ is given in binary.  This implies
$p\le N/(32\log2)\le N/16$, so the preceding proof applies.

In the remaining case $p>N/(32\log2)$, use the coprime construction
of Section~\ref{cop:section} at the fixed ratio $v_0=2^{-64}$.
Its support tables have at most
\[
 \frac{N}{64\log2}+2\le\frac{N}{32\log2}<p
\]
passes, since $N\ge256\log2$.  Its fixed-input mean is
$O(n\log n)$ with one absolute constant.  This is $O(np)$ in the
present range, and hence is bounded by \eqref{hyb:uniform-bound}.
These cases give a completely specified construction for all $n,p$.
The large fixed constants and cutoff are used to make the theorem uniform;
no practical small-input advantage is claimed for the insertion fallback.

Every distribution described here depends only on $n,p$ and previous
gaps.  Each support branch is a complete legal table.  Averaging its
uniform-input mean therefore selects one fixed table with no larger mean.
All branches have $O(\log n)$ actual passes: the main branch satisfies
\eqref{hyb:main-range}, and the fixed-ratio fallback decreases geometrically.
Arithmetic and finite-set sampling are polynomial in the numerical $n$
and the encoding length of the pass budget.

For $p=O(\log n)$, support enumeration branches at most $n$ ways per
pass and has at most $n^p=\exp(O(\log^2n))$ leaves.  The rational
probabilities have polynomial bit length, and depth-first enumeration
uses polynomial space.  Apply Theorem~\ref{prg:extract} to the same
complete support.  Its deterministic mean oracle dominates the enumeration
time and returns a table whose mean exceeds the joint bound by at most two.
This gives the stated deterministic time and space without asserting
a worst-input guarantee for the selected table.
\end{proof}

\begin{proof}[Proof of Corollary~\ref{hyb:coefficient}]
For fixed $0<c\le1$, put $p=\lfloor c\log n\rfloor$ in
Theorem~\ref{hyb:uniform}.  Then
\[
 \frac{p}{\log n}\longrightarrow c,
 \qquad
 \frac{3\log n+\log q_n}{p+3/2}\longrightarrow\frac3c.
\]
The constant in \eqref{hyb:uniform-bound} is independent of $p,n,c$,
so $K_*(c)\le Cce^{3/c}$.  The additive two from deterministic
extraction vanishes after division by $n\log n$.  The lower bound is
the classical encoding argument already proved in Proposition~\ref{cop:K}.
\end{proof}

The factor $q_n$ records the elementary prime-divisor collision estimate.
The prime preparation permits roughly one third of a sparse pass budget
to be spent reducing uncertainty before the coprime suffix.  The resulting
exponent constant three improves the preceding uniform-mean upper bound,
but does not match the classical constant one.  In particular, for growing
$p$ the result is not a multiplicatively tight average-case characterization
of optimal increment tables.

\section{Deterministic extraction of the hybrid table}
\begin{proof}[Proof of Theorem~\ref{main:construction}]
Theorem~\ref{hyb:uniform} supplies an explicitly enumerable support
$\mathcal S_{n,p}$ of legal tables with at most $p$ passes and the stated
joint mean. It has at most $n^p$ branches; all endpoints, filters and
branch descriptions are computable with polynomial space.
For $p=O(\log n)$, depth-first enumeration costs
$\exp(O(\log^2n))$ apart from mean-oracle calls. Apply
Theorem~\ref{prg:extract}: minimizing $\widehat C(H)$ over this support
selects a table whose actual mean is at most the support mean plus two.
The additive-one error is used once at the selected table and once at
the best support table. The oracle's subexponential time dominates the
support size, and its workspace can be reused for successive branches.

For each fixed $c>0$, substitute $p=\lfloor c\log n\rfloor$.
The upper bound becomes $O_c(n\log n)$; the comparison decision-tree
bound $\overline C(H)\ge\log_2(n!)$ gives the matching order.
Only sufficiently large $n$, with positive budget, enter this corollary.
\end{proof}

\section{Limits and further directions}
The uniform mean upper bound improves its low-pass exponent through an
original-input preparation. Its exponent constant three does not match
the lower coefficient one in \eqref{main:coefficient}. A complete
characterization of general optimal increments, or a tight bound uniform
in all growing pass allowances, remains open here. Removing the original
count baseline alone does not supply the missing contraction or lower
recurrence. The preparation and suffix must be analyzed on their actual
shared history.

The mean oracle approximates each table's complete cost. Its extraction
improves the deterministic preprocessing guarantee of the companion
manuscript; it does not establish determinism for the first time.
It does not compute an exact optimum over all $2^{n-2}$ legal tables
in the stated time. The extraction theorem selects from a proved support. Polynomial
deterministic construction and general deterministic worst-input optimality
are not established. The PRG seed length fixes the present preprocessing
exponent, but no lower bound excludes a better specialized method.

Finite checks accompany the proofs. The marked-key identities were
checked on every legal table for $2\le n\le7$, covering 173,870 literal
permutation runs. The new checks cover exact parameter inequalities,
integer rounding, true two-pass terminal outputs and virtual initial
gaps. They do not implement the external PRG, and finite experiments
are not premises of any asymptotic theorem.

\end{document}